\pdfoutput=1
\documentclass[10pt,final]{ieeeconf}

\usepackage{booktabs}
\usepackage{microtype}
\usepackage{listings}

\definecolor{sgpaper}{HTML}{F6F4EE}
\definecolor{sgink}{HTML}{1D1D1C}
\definecolor{sgteal}{HTML}{1E6B5E}
\definecolor{sgochre}{HTML}{9A6F08}
\definecolor{sgstone}{HTML}{76756D}
\lstdefinelanguage{Faust}{
  morekeywords={import,declare,with,process,hslider},
  sensitive=true,
  morecomment=[l]{//},
  morestring=[b]",
}
\newcommand{\best}[1]{\textbf{#1}}
\newcommand{\us}{\_\allowbreak}
\newcommand{\hy}{-\allowbreak}

\title{From Audio to Editable Code: Bi-Level Neuro-Symbolic Synthesis of Audio DSP Programs}

\addauthor{Zhengyang Ma}{}
\addaffiliation{1}{}{The Hong Kong University of Science and Technology\\}
\addemail{1}{zmaaf@connect.ust.hk}

\thanks{This work has been submitted to the IEEE for possible publication. Copyright may be transferred without notice, after which this version may no longer be accessible. \textbf{InvDSP} code \& benchmarks: \url{https://github.com/zmk5566/InvDSP}; live audio demos \& 24 in-browser Faust WebAssembly plugins: \url{https://zmk5566.github.io/InvDSP/}.}

\begin{document}
\bstctlcite{IEEEexample:BSTcontrol}

\maketitle

\begin{abstract}
Reverse-engineering an unknown audio processor from active paired dry/wet recordings into standalone, real-time, editable digital signal processing (DSP) code couples discrete topology search with sensitive continuous parameters over non-differentiable execution. Fixed-rack optimizers tune only static chains, while multimodal LLMs (MLLMs) stall by listening alone (4.25\,dB multi-resolution STFT after 9 rounds on a 4-task subset). We introduce a training-free bi-level neuro-symbolic framework for single-track effects and symbolic-to-audio synths: an outer LLM synthesizes signal graphs from task-agnostic probes and API lookup, while an inner compiled engine fits parameters via derivative-free search over a phase-tolerant spectral--modulation loss, returning residuals and bound flags. Across 228 InvAFx-12 runs (12 stereo effects, including pure-JS black boxes, on four disjoint songs), our method cuts GPT-6.3-Astra audio-only error by 44.0\% (4.43 to 2.48\,$\pm$\,0.03\,dB, $p{<}0.001$), beats 540-eval fixed-rack CMA-ES ($p{=}0.027$) and Coord+ES ($p{=}0.042$) at RTF 0.047, cuts Best-of-3 std 5.0$\times$, lets audio-blind DeepSeek-Flash beat native-audio MLLMs ($p{=}0.005$), and transfers to polyphonic synths (InvSynth-4, 4.77\,dB).
\end{abstract}

\section{Introduction}
\label{sec:intro}

Given an original (``dry'') recording and its processed (``wet'') output obtained by exciting an unknown black-box processor with a known probe, recovering standalone, real-time digital signal processing (DSP) source code lets engineers inspect, edit, and reuse that effect on unseen audio. In multimedia workflows, this enables migrating proprietary plugins or hardware effects into lightweight, human-editable WebAssembly, mobile, or game-audio DSP modules without opaque neural surrogates or fixed knob presets. We study this problem under \emph{active paired A/B profiling} and term it paired \emph{Audio-to-DSP program synthesis}.

Solving this directly from waveforms forms a \emph{mixed discrete--continuous, non-differentiable black-box inverse problem}: linear, nonlinear, and time-varying stages interact in arbitrary order while compiled DSP execution cannot generally be differentiated over discrete routing or control logic. Prior paradigms therefore solve only half the problem (Table~\ref{tab:related}): differentiable graphs~\cite{engel2020ddsp,lee2023blind,lee2024grafx} and black-box optimizers~\cite{steinmetz2024stito,jo2026ctagfx} fit continuous parameters inside closed libraries or static racks; tool-calling audio-LLM agents~\cite{doh2026llm2fxtools,koo2026mixagent} require supervised training over closed digital audio workstation (DAW) plugins; and joint code--audio embeddings~\cite{braun2026peace} retrieve static snippets without synthesizing topologies or fitting parameters.

Native-audio multimodal LLMs (MLLMs) might appear to bypass these limits by listening to dry/wet audio and revising code iteratively. Instead, our study reveals a sharp structural mismatch: native-audio MLLMs stall early, oscillate on coupled parameters, and on weaker models degrade below dry bypass---even 9 full-history listening rounds with API lookup barely improve accuracy on a 4-task subset ($4.42 \to 4.15$\,dB oracle best across Rounds~4--9; $4.25$\,dB probe-selected multi-resolution STFT [MR-STFT]). LLMs excel as \emph{discrete symbolic architects} yet fail as calibrated continuous optimizers; conversely, a compiled DSP engine cannot invent graphs, yet once compiled (${\sim}66$\,ms) it evaluates hundreds of parameter vectors without recompilation.

\begin{figure*}[t]
  \centering
  \includegraphics[width=0.94\textwidth]{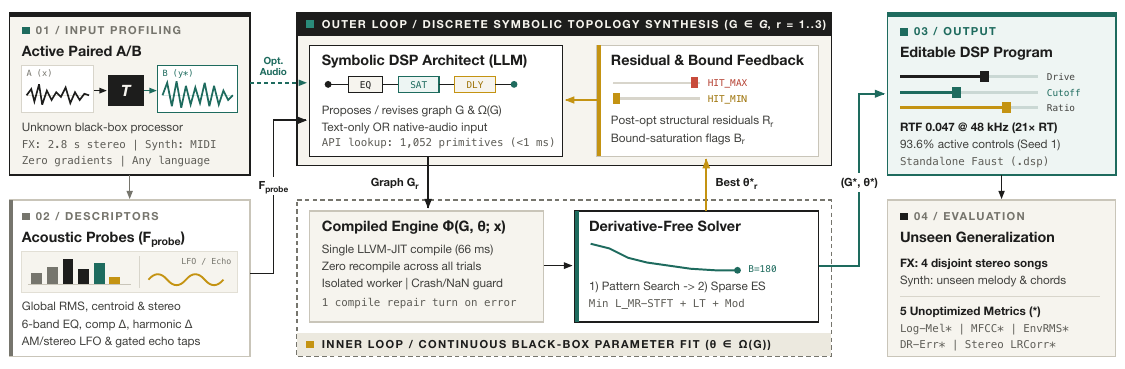}
  \caption{Training-free Bi-Level Neuro-Symbolic Audio-to-DSP framework (\textbf{InvDSP}) under active paired A/B profiling: the outer loop synthesizes discrete signal graphs $G \in \mathcal{G}$ from task-agnostic probes $\mathcal{F}_{\text{probe}}$, optional audio, and residual/bound feedback $(\mathcal{R}_r, \mathcal{B}_r)$; the inner loop fits bounded parameters $\theta \in \Omega(G)$ in a compiled sandbox (Faust + headless LLVM-JIT).}
  \label{fig:arch}
\end{figure*}

To resolve this mismatch, we introduce a training-free \textbf{Bi-Level Neuro-Symbolic} framework (Fig.~\ref{fig:arch}) decoupling discrete graph discovery from continuous parameter grounding for static/periodic-LFO single-track effects and symbolic-to-audio synths. An outer LLM proposes editable DSP programs and bounds from task-agnostic probes, optional raw audio, and a local API lookup; an inner single-compile engine fits parameters via derivative-free search over a phase-tolerant spectral--modulation loss, returning residuals and bound-saturation flags for targeted revision. Though instantiated in Faust, the method is syntax-independent. Our contributions are:
\begin{itemize}\setlength{\itemsep}{0.2pt}\setlength{\topsep}{1pt}\setlength{\leftmargin}{9pt}
  \item \textbf{Bi-Level Formulation:} Decouples outer symbolic topology synthesis from inner single-compile derivative-free fitting via residual and bound-saturation feedback.
  \item \textbf{Leakage-Free True-Stereo Benchmark (\textbf{InvAFx-12}):} 12 stereo effects across six families---including two pure-JS black boxes with zero Faust ground truth---tested on four disjoint songs via five unoptimized metrics.
  \item \textbf{Multi-Seed \& Fixed-Rack Validation:} Across 228 runs (four LLMs, two 540-eval fixed racks), \texttt{GPT-6.3-Astra} \texttt{BL-Audio} achieves $2.48{\pm}0.03$\,dB MR-STFT, beating \texttt{audio\us only}, CMA-ES~\cite{hansen2001cmaes}, and Coord+ES at real-time factor (RTF) 0.047, while audio-blind \texttt{DeepSeek-Flash} (\texttt{BL-Text}, $3.20{\pm}0.31$\,dB) beats native-audio MLLMs.
  \item \textbf{Boundaries \& Cross-Modal Transfer:} Maps a 9-round listening ceiling, verifies a 6-stage reverb crossover, and transfers via probe adaptation to polyphonic synths (\textbf{InvSynth-4}, 4.77\,dB, 4/4 sweep).
\end{itemize}

Full hyperparameters, per-task tables, forensics, and verbatim code appear in Appendices~\ref{app:method}--\ref{app:forensics}.

\section{Related work}
\label{sec:related}

Table~\ref{tab:related} compares adjacent paradigms. \textbf{Effect Estimation:} DDSP~\cite{engel2020ddsp} introduced gradient-based fitting with MR-STFT loss~\cite{steinmetz2020auraloss}; Lee et al.\ trained a neural graph predictor (Blind APG~\cite{lee2023blind}) and built differentiable PyTorch effect graphs (GRAFX~\cite{lee2024grafx}). For non-differentiable black boxes, ST-ITO~\cite{steinmetz2024stito} runs CMA-ES~\cite{hansen2001cmaes} over fixed racks using \texttt{AFx-Rep} embeddings, remaining limited to static chains. We overcome both closed-library and fixed-chain limits by synthesizing arbitrary DSP graphs while offloading non-differentiable fitting to a single-compile derivative-free solver. \textbf{LLM Agents \& Audio Code:} LLM2Fx-Tools~\cite{doh2026llm2fxtools} (supervised fine-tuning) and MixAgent~\cite{koo2026mixagent} (learned critic, noting naive MLLM self-correction degrades audio) schedule closed DAW plugins. Zhang et al.~\cite{zhang2024benchmarking} and Kouteili et al.~\cite{kouteili2025embedding} study audio-code generation and alignment, IteraSong~\cite{lu2026iterasong} edits symbolic DAW tracks, and PEACE~\cite{braun2026peace} retrieves DSP snippets via joint embeddings; we bridge this gap training-free by grounding open-vocabulary DSP synthesis with acoustic probes, compiled continuous fitting, and residual/bound feedback. \textbf{Synths \& Cross-Domain Inverse Synthesis:} Fixed-synth matching spans CNNs (InverSynth~\cite{barkan2019inversynth}) and \texttt{CLAP}-guided search (CTAG~\cite{cherep2024ctag}, CTAG-FX~\cite{jo2026ctagfx}). Cross-domain neuro-symbolic inverse synthesis---DreamCoder~\cite{ellis2021dreamcoder}, CSGNet~\cite{sharma2018csgnet}, and procedural materials (MATch~\cite{shi2020match}, Hu et al.~\cite{hu2022inverse})---recovers editable procedural code; we extend this paradigm to non-differentiable real-time audio DSP without supervised graph datasets.

\begin{table}[t]
  \centering
  \caption{Comparison of Audio-to-DSP Reverse-Engineering Paradigms.}
  \label{tab:related}
  \setlength{\tabcolsep}{2.2pt}
  \renewcommand{\arraystretch}{1.02}
  \scriptsize
  \resizebox{\columnwidth}{!}{%
  \begin{tabular}{@{}lcccc@{}}
    \toprule
    \textbf{Method} & \textbf{Output} & \textbf{Topology} & \textbf{Param.\ Opt.} & \textbf{No Task Tr.} \\
    \midrule
    Blind APG~\cite{lee2023blind} & Effect graph & Closed lib & Neural pred. & $\times$ \\
    GRAFX~\cite{lee2024grafx} & PyTorch graph & Closed lib & Grad.\ (DDSP) & \checkmark \\
    ST-ITO~\cite{steinmetz2024stito} & Knob vector & Fixed chain & CMA-ES & \checkmark$^\star$ \\
    CTAG / CTAG-FX~\cite{cherep2024ctag,jo2026ctagfx} & Synth preset & Fixed synth & Iterative opt. & \checkmark$^\star$ \\
    InverSynth~\cite{barkan2019inversynth} & Synth preset & Fixed synth & Feedforward NN & $\times$ \\
    LLM2Fx-Tools~\cite{doh2026llm2fxtools} & Plugin calls & Closed (9) & Open-loop SFT & $\times$ \\
    MixAgent~\cite{koo2026mixagent} & DAW plugins & Closed DAW & Learned critic & $\times$ \\
    PEACE~\cite{braun2026peace} & DSP code & Retrieval & None & $\times$ \\
    \midrule
    \textbf{Ours (Bi-Level)} & \textbf{Editable DSP} & \textbf{Open (arb.)} & \textbf{Derivative-free} & \textbf{\checkmark}$^\dagger$ \\
    \bottomrule
  \end{tabular}}
  \\[1pt]
  \raggedright\scriptsize{$^\star$\,Uses pre-trained embeddings (\texttt{AFx-Rep}/\texttt{CLAP}); $^\dagger$\,uses off-the-shelf pre-trained LLMs/MLLMs (zero audio-DSP task fine-tuning).}
\end{table}

\section{Bi-level neuro-symbolic method}
\label{sec:method}

Sections~\ref{sec:formulation}--\ref{sec:inner} define our syntax-independent method; Faust/LLVM-JIT instantiation and hyperparameters appear in Sec.~\ref{sec:impl} and Appendix~\ref{app:method}.

\subsection{Active paired A/B profiling and bi-level formulation}
\label{sec:formulation}
Given an unknown stereo black-box processor $\mathcal{T}$ at sample rate $f_s$, we excite $\mathcal{T}$ with a known true-stereo probe $x \in \mathbb{R}^{2 \times T}$ (input \textbf{A}) to observe $y^\star = \mathcal{T}(x)$ (target \textbf{B}). Differential \textbf{A}\,$\to$\,\textbf{B} analysis guides outer topology discovery, while matching candidate output $\hat{y}$ to $y^\star$ grounds inner continuous parameters. Let $\mathcal{G}$ denote valid parameterized DSP programs, where each graph $G \in \mathcal{G}$ exposes $d{=}d(G)$ bounded controls in $\Omega(G) = \prod_{i=1}^{d}[\underline{\theta}_i, \overline{\theta}_i]$ and $\Phi(G, \theta; x)$ renders stereo audio:
\begin{align}
  G^\star &= \arg\min_{G \in \mathcal{G}} \;\; \mathcal{L}_{\text{inner}}\!\bigl(\Phi(G, \theta^\star(G);\, x),\, y^\star\bigr), \label{eq:outer}\\
  \theta^\star(G) &= \arg\min_{\theta \in \Omega(G)} \;\; \mathcal{L}_{\text{inner}}\!\bigl(\Phi(G, \theta;\, x),\, y^\star\bigr). \label{eq:inner}
\end{align}
Decoupling \eqref{eq:outer}--\eqref{eq:inner} compiles each $G$ once so \eqref{eq:inner} becomes bounded black-box continuous optimization, while \eqref{eq:outer} evaluates each candidate topology at its fitted parameters $\theta^\star(G)$.

\subsection{Task-agnostic acoustic probe operators}
\label{sec:probes}
To ground discrete synthesis without task-specific priors, $\mathcal{F}_{\text{probe}}(x, y^\star)$ analyzes a composite true-stereo probe $x$ combining a broadband chord burst (transients and echoes), a silent tail window (decay and reverb), and a quiet-to-loud sustained stereo phrase (dynamics, nonlinearity, and LFO modulation). $\mathcal{F}_{\text{probe}}$ extracts five physical descriptor groups:
(1) \emph{Global/Spatial}: active/tail RMS, crest factor, spectral centroid, side-to-mid ratio $\text{stereoDiff}$, and L--R correlation $\rho_{LR}$;
(2) \emph{Spectral Transfer}: multi-band log-magnitude transfer deltas plus resonant peak/notch detection;
(3) \emph{Dynamics/Nonlinearity}: quiet-minus-loud gain compression $\Delta_{\text{comp}}$ and level-dependent upper-harmonic shift $\Delta_{\text{nl}}$;
(4) \emph{Modulation}: detrended low-frequency AM and side-channel modulation FFT peaks and depths; and
(5) \emph{Gated Echo/Tail}: onset cross-correlation L/R delay taps, tail decay slope, and tail crest factor (exact analysis windows in Appendix~\ref{app:method}).

\subsection{Outer loop: Symbolic synthesis and residual feedback}
\label{sec:outer}
Across outer rounds $r = 1 \dots R$, an LLM proposal operator generates candidate graph $G_r$ and parameter bounds $\Omega(G_r)$:
\begin{equation}
  G_r \sim \pi_{\text{LLM}}\!\bigl(\mathcal{F}_{\text{probe}}(x, y^\star),\, \mathcal{A}_{\text{opt}},\, \{G_k, \mathcal{R}_k, \mathcal{B}_k\}_{k<r}\bigr),
  \label{eq:proposal}
\end{equation}
where $\mathcal{A}_{\text{opt}}$ is optional raw audio. Tool-capable models may query a local DSP API index, and compile errors trigger one compiler-guided repair turn. After inner convergence to $\hat{y}_r = \Phi(G_r, \theta^\star_r; x)$, two compact feedback signals guide Round $r{+}1$:
(1) \textbf{Structural Residuals} $\mathcal{R}_r = \mathcal{R}(x, y^\star, \hat{y}_r)$ summarizing remaining spectral, modulation, echo, and envelope mismatches; and
(2) \textbf{Bound-Saturation Flags} $\mathcal{B}_r = \{i : u^\star_{r,i} \le \epsilon_b \text{ or } u^\star_{r,i} \ge 1{-}\epsilon_b\}$ (\texttt{HIT\_MIN}/\texttt{HIT\_MAX} in normalized coordinates), distinguishing under-ranged controls from missing stages. Outer revision terminates early once reference errors satisfy target stop gates.

\subsection{Inner loop: Phase-tolerant derivative-free optimization}
\label{sec:inner}
For fixed $G$, a bijection $\psi: [0,1]^d \to \Omega(G)$ applies logarithmic scaling to wide-range frequency, time, rate, and $Q$ controls and linear scaling otherwise. To tolerate arbitrary initial LFO phase in modulation effects, we minimize a composite objective:
\begin{equation}
  \mathcal{L}_{\text{inner}} = \mathcal{L}_{\text{MR-STFT}} + \lambda_{\text{LT}}\,\mathcal{L}_{\text{LT}} + \lambda_{\text{Mod}}\,\mathcal{L}_{\text{Mod}}.
  \label{eq:loss}
\end{equation}
Letting $S^{(N)}_c(t,k)$ be the floored Hann-windowed STFT log-magnitude (dB) of channel $c \in \{L, R\}$ at frame $t$, bin $k$ across window set $\mathcal{N}$ over active time--frequency mask $\mathcal{M}_N$:
\begin{align}
  \mathcal{L}_{\text{MR-STFT}} &= \frac{1}{|\mathcal{N}|}\!\sum_{N\in\mathcal{N}}\! \frac{1}{|\mathcal{M}_N|}\!\sum_{\mathcal{M}_N}\!\bigl|S^{(N)}_c-\hat{S}^{(N)}_c\bigr|, \label{eq:mrstft} \\
  \mathcal{L}_{\text{LT}} &= \frac{1}{|\mathcal{M}_{\text{LT}}|}\!\sum_{(c,k)\in\mathcal{M}_{\text{LT}}}\!\bigl|\bar{S}_c(k)-\hat{\bar{S}}_c(k)\bigr|, \label{eq:ltspec}
\end{align}
where $\bar{S}_c(k)$ is the frame-RMS-averaged long-term stereo log-spectrum, and the phase-invariant modulation term $\mathcal{L}_{\text{Mod}}$ compares low-frequency FFT magnitudes of detrended stereo RMS and side-channel envelopes (Appendix~\ref{app:method}). Under budget $B$ evaluations per round, we minimize \eqref{eq:loss} without gradients or recompilation in two stages: (1) \textbf{Coarse-to-Fine Coordinate Pattern Search} to lock dominant gains, cutoffs, and delays; and (2) \textbf{Adaptive Sparse $(1{+}1)$-ES} to refine coupled controls via sparse and full perturbations with $1/5$-th success-rule step-size adaptation. Winning $\theta^\star$ values are written directly back into $G^\star$'s source defaults.

\section{Experimental design and benchmarks}
\label{sec:protocol}

\subsection{Research questions}
\label{sec:rqs}
We test four research questions:
\textbf{RQ1 (Modality):} raw listening (\texttt{audio\us only}) vs.\ zero-audio probes (\texttt{probes\us only}/\texttt{BL-Text}) vs.\ combined (\texttt{BL-Audio});
\textbf{RQ2 (Offloading \& Feedback):} multi-round listening vs.\ inner fitting, and $(\mathcal{R}_r, \mathcal{B}_r)$ feedback vs.\ blind Best-of-3 restarts;
\textbf{RQ3 (Open vs.\ Fixed):} bi-level synthesis vs.\ 540-eval fixed racks (CMA-ES, Coord+ES) and 6-stage reverb masking;
\textbf{RQ4 (Cross-Modal):} symbolic-to-audio synths without a dry audio anchor.

\subsection{Benchmarks and evaluation metrics}
\label{sec:benchmarks}
Existing datasets do not benchmark cross-language black-box DSP code synthesis: PEACE~\cite{braun2026peace} targets Faust-only retrieval, LP-Fx~\cite{doh2026llm2fxtools} schedules closed DAW plugins, and GRAFX~\cite{lee2024grafx} uses differentiable PyTorch graphs. We build two leakage-free benchmarks:

\textbf{InvAFx-12 (True-Stereo Effects).} Twelve stereo chains span six families: \emph{Nonlinear} (asymmetric drive, bitcrush+bandpass), \emph{Spectral/Spatial} (resonant tilt EQ, Haas widener+scoop), \emph{Dynamics} (bus and 3-band Linkwitz--Riley compressors), \emph{Modulation} (quadrature tremolo, chorus), \emph{Time--Space} (saturated asymmetric delay, dark hall reverb), and two \emph{External Pure-JS Black Boxes} (sample-by-sample JS compressor+fuzz+EQ \texttt{afx\_11} and tilt+ping-pong delay \texttt{afx\_12}, zero Faust GT). Fitting uses one $2.8$\,s stereo probe; testing runs standalone \texttt{.dsp} code on \textbf{four disjoint $2.5$\,s stereo songs} (0\% overlap, preventing any waveform or harmonic leakage between profiling and evaluation). Besides \texttt{MR-STFT} and \texttt{LT-Spec}, five strictly unoptimized metrics ($^*$) score spectrum (64-band \texttt{Log-Mel*}, 13-dim \texttt{MFCC*}), envelope ($20$\,ms \texttt{EnvRMS*}), dynamic range (\texttt{DR-Err*}), and stereo correlation (\texttt{LRCorr*}). Across $N{=}225$ compiled Table~\ref{tab:main_invafx} runs, \texttt{EnvRMS*} ($r{=}0.72$), \texttt{DR-Err*} ($r{=}0.40$), and \texttt{LRCorr*} ($r{=}0.38$) confirm orthogonal temporal, dynamic, and spatial fidelity (Appendix~\ref{app:protocol}).

\textbf{InvSynth-4 (Zero-Hint Polyphonic Synths).} Using MIDI notes strictly as a symbolic control interface, \textbf{InvSynth-4} spans four polyphonic synths---acid subtractive, 2-op FM bell, Karplus--Strong pluck, and stereo triple-saw pad---with \emph{zero} architecture hints. Probe adaptation extracts 3-note ADSR, centroid sweep, harmonics $H_1$--$H_6$, and stereo width, tested on an unseen 4-note dynamic melody and 3-/4-voice chords (Appendix~\ref{app:protocol}).

\begin{table*}[t]
  \centering
  \caption{Audited \textbf{InvAFx-12} results across 4 disjoint true-stereo songs (228 method runs + 12 bypass refs; all rows dry-bypass penalized on compile failure). \texttt{BL-*} denotes our bi-level framework instantiated across LLM backbones; metrics marked $^*$ are strictly unoptimized. Lower is better ($\downarrow$).}
  \label{tab:main_invafx}
  \setlength{\tabcolsep}{2.7pt}
  \renewcommand{\arraystretch}{1.01}
  \scriptsize
  \resizebox{\textwidth}{!}{%
  \begin{tabular}{@{}lcccccccccccc@{}}
    \toprule
    \textbf{Method / Condition} & \textbf{Aud.} & \textbf{Comp.} & \textbf{MR-STFT (M/Med)} & \textbf{LT-Spec} & \textbf{Log-Mel* (M/Med)} & \textbf{MFCC*} & \textbf{EnvRMS*} & \textbf{DR-Err*} & \textbf{LRCorr*} & \textbf{Params} & \textbf{Evals} & \textbf{Win CMA/Crd} \\
    \midrule
    Dry Bypass (No FX) & -- & 12/12 & 6.38 / 6.31 & 5.18 & 5.84 / 5.86 & 26.79 & 5.10 & 3.24 & 0.217 & 0.0 & 0 & 0/12 \,/\, 0/12 \\
    \texttt{Gemini-3.8} (\texttt{audio\us only}) & \checkmark & 12/12 & 7.31 / 7.43 & 5.34 & 6.50 / 6.70 & 29.46 & 4.00 & 3.61 & 0.226 & 6.6 & 0 & 1/12 \,/\, 1/12 \\
    \texttt{GPT-6.3-Astra} (\texttt{audio\us only}, clean) & \checkmark & 12/12 & 4.43 / 5.02 & 2.99 & 3.89 / 4.30 & 18.31 & 2.39 & 2.06 & 0.141 & 6.5 & 0 & 4/12 \,/\, 1/12 \\
    \texttt{GPT-6.3-Astra} (\texttt{probes\us only}, clean) & $\times$ & 12/12 & 3.65 / 3.71 & 1.88 & 3.10 / 3.49 & 13.44 & 1.85 & 2.00 & 0.150 & 11.2 & 0 & 6/12 \,/\, 4/12 \\
    \midrule
    \texttt{GPT-5.3-Codex} (\texttt{BL-Text}) & $\times$ & 12/12 & 3.50 / 2.62 & 1.53 & 2.88 / 2.05 & 13.26 & 1.41 & 1.42 & 0.190 & 16.0 & 285 & 5/12 \,/\, 7/12 \\
    \texttt{Gemini-3.8} (\texttt{BL-Audio}, no tools)$^\dagger$ & \checkmark & 11/12 & 3.31 / 2.17 & 1.64 & 2.75 / 2.22 & 12.92 & 1.47 & 1.34 & 0.143 & 13.1 & 360 & 7/12 \,/\, 6/12 \\
    \texttt{Gemini-3.8} (\texttt{BL-Audio}, +tools)$^\dagger$ & \checkmark & 11/12 & 3.41 / 2.68 & 1.70 & 2.84 / 2.25 & 13.26 & 1.73 & 1.97 & 0.191 & 13.2 & 315 & 7/12 \,/\, 5/12 \\
    \texttt{DeepSeek-Flash} (\texttt{BL-Text}, 3S) & $\times$ & 35/36 & 3.20$\pm$0.31 / 2.95 & 1.45 & 2.63$\pm$0.27 / 2.62 & 11.94 & 1.34 & 1.43 & 0.178 & 17.2 & 370 & 6/12 \,/\, 2/12 \\
    \texttt{GPT-6.3-Astra} (\texttt{BL-Text}) & $\times$ & 12/12 & 2.80 / 2.09 & 1.14 & 2.31 / 1.92 & 10.49 & 1.14 & 1.25 & 0.092 & 15.4 & 345 & 7/12 \,/\, 7/12 \\
    \texttt{GPT-6.3-Astra} (\texttt{BL-R1-Only}) & $\times$ & 12/12 & 2.78 / 2.12 & 1.18 & 2.27 / 1.94 & 10.46 & 1.08 & 1.18 & 0.153 & 15.2 & 180 & 8/12 \,/\, 8/12 \\
    \texttt{GPT-6.3-Astra} (\texttt{Bo3 NoFB}, 3S OR) & \checkmark & 36/36 & 2.63$\pm$0.16 / 2.23 & \best{1.01} & 2.14$\pm$0.14 / 1.88 & 10.07 & \best{0.97} & \best{1.01} & 0.117 & 14.4 & 370 & 9/12 \,/\, 9/12 \\
    \midrule
    Fixed-Rack (\texttt{CMA-ES}, 540, 0 LLM) & -- & 12/12 & 3.23 / 2.79 & 1.62 & 2.70 / 2.47 & 12.95 & 1.50 & 1.33 & 0.089 & 23.0 & 540 & -- \\
    Fixed-Rack (\texttt{Coord+ES}, 540, 0 LLM) & -- & 12/12 & 2.55 / 2.65 & 1.19 & 2.08 / 2.23 & 9.73 & 1.20 & 1.17 & \best{0.079} & 23.0 & 540 & -- \\
    \textbf{\texttt{GPT-6.3-Astra} (\texttt{BL-Audio}, 3S OR)} & \textbf{\checkmark} & 36/36 & \best{2.48$\pm$0.03} / 2.14 & 1.09 & \best{2.00$\pm$0.03} / 1.89 & \best{9.25} & 0.99 & 1.11 & 0.103 & 15.1 & 350 & \best{11/12 \,/\, 10/12} \\
    \bottomrule
  \end{tabular}}
  \\[1pt]
  \raggedright\scriptsize{$^\dagger$\,\texttt{Gemini} compiled-only (11/12): 3.04 (no tools) vs.\ 3.03\,dB (+tools); 10 common tasks: 2.75 vs.\ 2.82\,dB. Multi-seed \textbf{Win} compares per-task 3-seed means. Cross-endpoint OpenAI Resp.\ \texttt{BL-Audio} S1 reached 2.38\,dB (12/12; 4-seed 2.45$\pm$0.06\,dB). Full per-seed and per-task tables appear in Appendix~\ref{app:results}.}
\end{table*}

\subsection{Baselines, models, and implementation details}
\label{sec:impl}
\textbf{Baselines \& Audited Protocol.} Because ST-ITO (\texttt{AFx-Rep}) and GRAFX cannot emit standalone code or wrap arbitrary pure-JS black boxes, we build paired 540-eval 23-parameter non-LLM \textbf{Fixed-Rack} baselines (zero LLM calls: HPF, compressor, saturation, EQ, LPF, chorus, delay, \texttt{re.stereo\us freeverb}) with full-covariance \textbf{CMA-ES}~\cite{hansen2001cmaes} and \textbf{Coord+ES}. Across 228 \texttt{InvAFx-12} runs (+12 bypass refs), we test direct-estimation baselines (\texttt{audio\us only}, \texttt{probes\us only}: same up-to-3 rounds, \texttt{lookup\us faust\us api}, 1-turn compile repair, 0 inner evals, no optimizer prompt), 3-seed \texttt{Bo3 NoFB} vs.\ 3-seed \texttt{BL-Audio}, both fixed racks, and four commercial API models (OpenAI \texttt{GPT-6.3-Astra}, \texttt{GPT-5.3-Codex}; 3-seed \texttt{DeepSeek-Flash}; Google \texttt{Gemini-3.8-Flash} $\pm$tools; $T{=}0.3$, \texttt{reasoning=low} where supported; dry-bypass penalty on compile failure; full ledger in Appendix~\ref{app:protocol}). \texttt{InvSynth-4} adds 17-parameter fixed subtractive synths (540 evals) and \texttt{PlainSine}.

\textbf{Faust/JIT Instantiation \& Hyperparameters.} We instantiate $\mathcal{G}$ in \textbf{Faust}~\cite{orlarey2009faust} (compiling to C++, VST, or WebAssembly), executing $\Phi$ in an isolated headless LLVM-JIT C++ sandbox~\cite{denoux2014faustlive} at $f_s{=}48$\,kHz with crash/NaN guards and a $<1$\,ms local \texttt{lookup\us faust\us api} index over 1,052 \texttt{stdfaust.lib} primitives (36 namespaces). Fixed hyperparameters: $2.8$\,s probe, $R{=}3$, $\epsilon_b{=}0.02$, stop gates ($\mathcal{L}_{\text{MR-STFT}}{\le}2.3$, $\mathcal{L}_{\text{LT}}{\le}1.8$\,dB), $\mathcal{N}{=}\{512,2048\}$ ($-60$\,dB floor, $-52$\,dB mask), $\lambda_{\text{LT}}{=}0.45$, $\lambda_{\text{Mod}}{=}0.35$ ($0.58$--$12$\,Hz FFT), and $B{=}180$ FX / $160$ synth evals/round ($\le 60\%$ Pattern Search, remainder Sparse $(1{+}1)$-ES; Appendix~\ref{app:method}).

\section{Experimental results and analysis}
\label{sec:results}

\subsection{InvAFx-12 ablations, feedback, and cross-model results}
\begin{figure}[t]
  \centering
  \includegraphics[width=0.96\columnwidth]{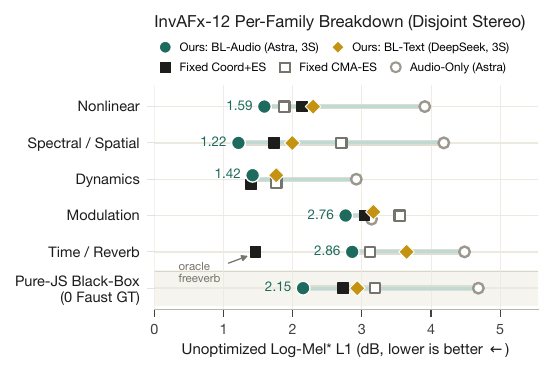}
  \caption{\textbf{InvAFx-12} per-family unoptimized \texttt{Log-Mel*} on 4 disjoint stereo songs, showing open-vocabulary gains on Nonlinear, Spectral, Modulation, and Pure-JS chains vs.\ oracle \texttt{freeverb} on Time/Rev.}
  \label{fig:invafx_main}
\end{figure}

Table~\ref{tab:main_invafx} and Fig.~\ref{fig:invafx_main} answer \textbf{RQ1}--\textbf{RQ2}; all $p$-values use strictly task-level ($N{=}12$) two-sided paired Wilcoxon signed-rank tests (full statistical matrix and per-task scores in Appendix~\ref{app:results}):

\textbf{1) Listening Alone Fails Parameter Grounding.} \texttt{Gemini-3.8} \texttt{audio\us only} (7.31\,dB) degrades \emph{below dry bypass} (6.38\,dB). Clean \texttt{GPT-6.3-Astra} \texttt{audio\us only} stalls at 4.43\,dB MR-STFT (3.89\,dB Log-Mel*, 2.39\,dB EnvRMS*), losing 11/12 tasks to both Coord+ES and \texttt{BL-Audio} ($p{=}0.00098$).

\textbf{2) Probes, Inner Fitting, and Feedback Stabilization.} Adding structured probes alone (\texttt{probes\us only}) lowers error by 17.6\% ($4.43 \to 3.65$\,dB), and adding inner optimization without audio (\texttt{BL-Text}) reaches 2.80\,dB. Combining audio, probes, inner fitting, and $(\mathcal{R}_r, \mathcal{B}_r)$ feedback (\texttt{BL-Audio}) achieves \textbf{36/36 compilation} and tight 3-seed stability: \textbf{2.48\,$\pm$\,0.03\,dB MR-STFT} ($-44.0\%$ vs.\ \texttt{audio\us only}, $p{=}0.00098$; 12/12 vs.\ \texttt{probes\us only}, $p{=}0.00049$), \textbf{2.00\,dB Log-Mel*}, and \textbf{0.99\,dB EnvRMS*} ($p{=}0.0068$). Against 3-seed \textbf{Best-of-3 No-Feedback restarts} (\texttt{Bo3 NoFB}, $2.63{\pm}0.16$\,dB), explicit feedback improves 9/12 task means ($p{=}0.129$, n.s.\ at $N{=}12$), cuts cross-seed standard deviation by \textbf{5.0$\times$}, and yields its largest gains on hard modulation and pure-JS chains (\texttt{afx\_07}: $2.97{\to}1.86$; \texttt{afx\_11}: $2.19{\to}1.76$; \texttt{afx\_12}: $3.95{\to}3.57$\,dB), while \texttt{Bo3} slightly edges \texttt{LT-Spec}, \texttt{EnvRMS*}, and \texttt{DR-Err*}. Single-seed \texttt{BL-R1-Only} (2.78) vs.\ \texttt{BL-Text} (2.80\,dB) reflects cross-run noise; within-trajectory outer revision improves Round~1 across every tested model (Appendix~\ref{app:results}).

\textbf{3) Cross-Model Transfer \& Ruling Out Base-Coding Confounds.} Wrapping audio-blind \texttt{DeepSeek\hy Flash} in our framework (\texttt{BL-Text}, 3 seeds, 35/36 compiled) reaches \textbf{3.20\,$\pm$\,0.31\,dB}, beating native-audio \texttt{GPT\hy 6.3\hy Astra} \texttt{audio\us only} by 27.8\% ($p{=}0.0049$) and matching CMA-ES (3.23\,dB). Wrapping \texttt{Gemini\hy 3.8} cuts penalized error by 53.4\% ($7.31{\to}3.41$\,dB; 3.03\,dB compiled), with toggling \texttt{lookup\us faust\us api} showing no tool confound (3.03 vs.\ 3.04\,dB). Crucially, per-round Faust telemetry rules out stronger base coding as a confound (Appendix~\ref{app:protocol}): \texttt{Astra} compiles 100\% of outer rounds (70/70, 4.71\,dB pre-opt R1 error, ${\sim}10$ reasoning tokens/task), whereas \texttt{DeepSeek} (80.4\%, 7.17\,dB pre-opt, 14.8k reasoning tokens), \texttt{Gemini+tools} (75.0\%, 8.96\,dB), and \texttt{Codex} (63.3\%, explaining its lower 285 evals; 9.25\,dB) start far weaker, yet inner fitting slashes their Round-1 error to 2.78--3.55\,dB and multi-round repair lifts task completion to 92--100\%.

\subsection{Open-vocabulary synthesis vs.\ fixed racks and code}
For \textbf{RQ3}, \texttt{GPT\hy 6.3\hy Astra} \texttt{BL\hy Audio} ($2.48{\pm}0.03$\,dB) significantly beats \textbf{both} 540-eval 23-parameter fixed racks on MR-STFT: outperforming \textbf{CMA-ES} (3.23\,dB) on \textbf{11/12 tasks} ($-23.2\%$, $p{=}0.027$; Log-Mel* $p{=}0.034$) and beating hybrid \textbf{Coord+ES} (2.55\,dB) on \textbf{10/12 tasks} ($p{=}0.042$; median $2.65{\to}2.14$\,dB; Log-Mel* $p{=}0.110$ and EnvRMS* $p{=}0.129$, n.s.). Excluding \texttt{afx\_05}/\texttt{afx\_10}---the two tasks where the fixed rack's built-in compressor/\texttt{freeverb} stages win---\texttt{BL\hy Audio} sweeps \textbf{10/10 tasks} ($2.31$ vs.\ $2.93$\,dB Coord+ES [$-21.2\%$] and $3.56$\,dB CMA-ES [$-35.1\%$]). On the two \textbf{external pure-JS black boxes} (\texttt{afx\_11}, \texttt{afx\_12}), \texttt{BL\hy Audio} scores \textbf{2.66\,dB} vs.\ 3.26\,dB Coord+ES and 3.74\,dB CMA-ES, ruling out target-language leakage.

\textbf{\texttt{LRCorr*} Root Cause.} \texttt{BL-Audio}'s \texttt{LRCorr*} ($0.103{\pm}0.033$) trails fixed racks (0.079--0.089) because $\mathcal{L}_{\text{inner}}$ supervises marginal $|L|,|R|$ spectra without a Mid/Side term, permitting occasional speculative \texttt{Stereo Width} drift on dual-mono tasks and spatial mismatch on decorrelated effects. On Seed~3, width sliders stayed near unity, reducing \texttt{LRCorr*} to \textbf{0.067} and beating both fixed racks (per-seed forensics in Appendix~\ref{app:forensics}).

\textbf{Speed, Active Controls, Code, and Cost.} Benchmarked on one quiet 48\,kHz Apple Silicon CPU thread (Appendix~\ref{app:forensics}): (i) synthesized code compiles in 65.9\,ms steady-state (vs.\ 143.0\,ms fixed rack), streams live 128-sample callbacks at mean \textbf{RTF = 0.0468} (\textbf{16--23$\times$ real time}, incl.\ IPC), and finishes $B{=}180$ evals in 25.4\,s (140.8\,ms/eval); (ii) sweeping all sliders across $[\underline{\theta}_i, \overline{\theta}_i]$ on 12 \emph{fitted} plugins confirms \textbf{93.6\% active controls} ($>0.5\%$ $L_2$ delta; 14.7/15.7 Seed~1; 8/12 100\% active) vs.\ \textbf{88.4\%} Coord+ES and \textbf{87.3\%} CMA-ES, using 34\% fewer controls (15.1 vs.\ 23); and (iii) single-thread end-to-end wall time is \textbf{est.\ 72.1\,s} (49.3\,s DSP+loss + 22.8\,s LLM)---\textbf{18.4\% faster} than \textbf{88.4\,s} for 540-eval fixed-rack search---at $\approx$\,USD\,0.04/task (9.9k/1.3k tokens). Fig.~\ref{fig:code_excerpt} excerpts pure-JS \texttt{afx\_11} (full 47-line source in Appendix~\ref{app:forensics}; 112 stereo clips and 24 live WebAssembly plugins covering \texttt{BL-Audio} and audio-blind \texttt{DeepSeek} on the project page).

\begin{figure}[t]
\begin{lstlisting}
import("stdfaust.lib"); declare name "Effect";
threshold = hslider("Compression Threshold dB", -25, -55, -5, 0.1);
ratio = hslider("Compression Ratio", 2.825, 1, 16, 0.01);
drive = hslider("Saturation Drive dB", 15.08, 0, 24, 0.1);
peakGain = hslider("Mid Peak Gain dB", 8.5, -4, 20, 0.1);
peakFreq = hslider("Mid Peak Frequency Hz", 1116.3, 350, 3000, 1);
cutoff = hslider("Lowpass Frequency Hz", 3133.3, 800, 12000, 1);
// ... (10 remaining sliders & helper definitions omitted)
tone = fi.low_shelf(bassGain,bassFreq)
     : fi.peak_eq_cq(peakGain,peakFreq,peakQ)
     : fi.lowpass(2,cutoff);
saturate(x) = ma.tanh(x*k)/k with { k = ba.db2linear(drive); };
process = compressor : (saturate,saturate) : (tone,tone)
        : widen : (*(amplitude),*(amplitude));
\end{lstlisting}
\caption{Abridged Faust excerpt (13 compact code lines from 47-line verbatim output in Appendix~\ref{app:forensics}) for pure-JS black box \texttt{afx\_11} (\texttt{GPT-6.3-Astra BL-Audio} OpenAI Resp.\ S1: 1.69\,dB MR-STFT, 1.36\,dB Log-Mel*; 3-seed OR mean 1.76\,dB).}
\label{fig:code_excerpt}
\end{figure}

\begin{figure*}[t]
  \centering
  \includegraphics[width=0.84\textwidth]{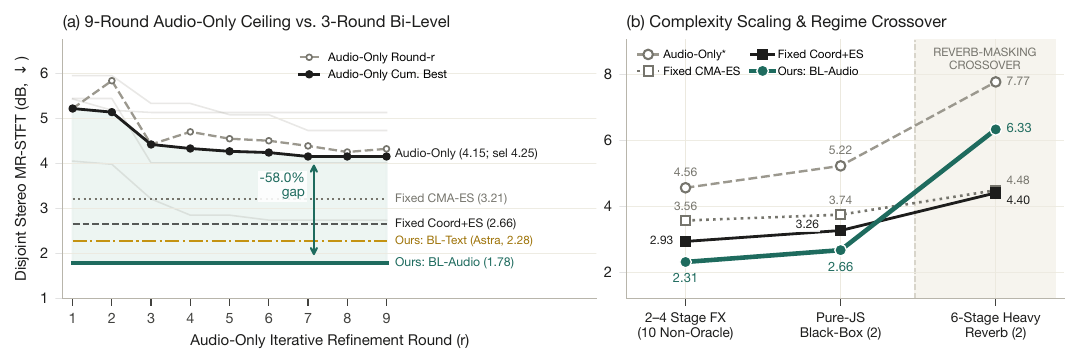}
  \vspace{-4pt}
  \caption{Disjoint-stereo boundaries: (a) clean 9-round \texttt{audio\us only} (faint lines: per-task cumulative best; \texttt{afx\_01} R1 compile failure dry-bypass penalized) saturates at 4.25\,dB vs.\ 1.78\,dB for 3-round bi-level ($-58.0\%$); (b) bi-level wins 2--4 stage and its Pure-JS (2) subset, while fixed racks (4.40--4.48\,dB) overtake open synthesis (6.33\,dB) under 6-stage reverb masking ($^*$6-stage \texttt{Audio-Only} is tool-free).}
  \label{fig:boundaries}
  \vspace{-4pt}
\end{figure*}

\subsection{9-round ceiling, audio synergy, and boundaries}
\textbf{Clean 9-Round Ceiling \& Audio Synergy (RQ1--RQ2).} Running clean \texttt{GPT\hy 6.3\hy Astra} \texttt{audio\us only} for 9 full-history rounds with API lookup on four representative tasks (\texttt{afx\_01}, \texttt{afx\_04}, \texttt{afx\_09}, \texttt{afx\_11}; Fig.~\ref{fig:boundaries}(a)) confirms rapid saturation: oracle cumulative best improves just 0.27\,dB across Rounds~4--9 ($4.42{\to}4.15$\,dB; lowest-probe-loss selected \textbf{4.25\,dB}, 78.6\,s wall time) vs.\ \textbf{1.78\,dB} for 3-round \texttt{BL\hy Audio} (\textbf{$-58.0\%$}, 2.38$\times$ lower error). Contrasting \texttt{BL\hy Text} against \texttt{BL\hy Audio} shows that structured probes suffice on static EQ and delay (\texttt{afx\_03}, \texttt{afx\_09}), whereas raw audio supplies decisive spatial cues on cross-channel chains (\texttt{afx\_04} Haas: $4.09{\to}2.45$; \texttt{afx\_12} ping-pong: $4.84{\to}3.57$; \texttt{afx\_07} tremolo: $3.41{\to}1.86$\,dB).

\textbf{6-Stage Reverb-Masking Crossover \& Physical Limits (RQ3).} On two 6-stage reverb-masked chains ending in heavy stereo hall/dark reverb (Fig.~\ref{fig:boundaries}(b); exact chain specs in Appendix~\ref{app:forensics}), \texttt{BL\hy Audio} (+tools) beats dry bypass (9.63\,dB) and tool-free \texttt{audio\us only} (7.77\,dB) at \textbf{6.33\,dB}, yet \textbf{both} fixed racks overtake open synthesis (\textbf{4.40} Coord+ES; \textbf{4.48\,dB} CMA-ES). Two mechanisms drive this crossover: (1) diffuse tail \emph{probe masking} causes the LLM to hedge with 22-parameter graphs, and (2) \emph{budget dilution} allocates just 8.2 evals/param/round vs.\ 540 contiguous evals on an oracle-reverb rack. Within \texttt{InvAFx-12}, \texttt{afx\_10} reverb comb-spread non-identifiability (oracle \texttt{freeverb} 0.87--2.23 vs.\ 5.97\,dB) and \texttt{afx\_08} chorus LFO phase sensitivity---where shifting the exact oracle LFO alone by $+90^\circ$--$180^\circ$ creates \textbf{5.82--6.39\,dB} frame-aligned MR-STFT error despite \textbf{1.10--1.40\,dB} LT-Spec (Appendix~\ref{app:forensics})---explain remaining residuals.

\begin{figure}[t]
  \centering
  \includegraphics[width=0.87\columnwidth]{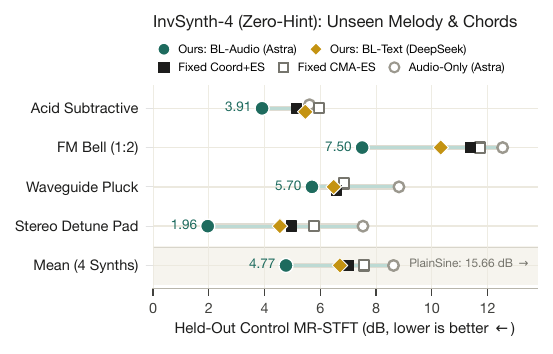}
  \vspace{-4pt}
  \caption{Zero-hint \textbf{InvSynth-4} (unseen melody \& chords): \texttt{BL-Audio} (4.77\,dB) sweeps both 540-eval fixed synths 4/4.}
  \label{fig:invsynth}
  \vspace{-3pt}
\end{figure}

\begin{table}[t]
  \centering
  \caption{Clean zero-hint \textbf{InvSynth-4} summary (unseen melody + chords; \texttt{BL-*}: ours).}
  \label{tab:invsynth}
  \setlength{\tabcolsep}{2.2pt}
  \renewcommand{\arraystretch}{1.01}
  \scriptsize
  \resizebox{\columnwidth}{!}{%
  \begin{tabular}{@{}lcccccc@{}}
    \toprule
    \textbf{Method} & \textbf{MR-STFT} & \textbf{LT} & \textbf{Log-Mel*} & \textbf{MFCC*} & \textbf{Env*} & \textbf{DR*} \\
    \midrule
    PlainSine Baseline & 15.66 & 14.01 & 16.48 & 61.18 & 6.62 & 8.11 \\
    \texttt{GPT-6.3-Astra} (\texttt{audio\us only}) & 8.62 & 4.10 & 8.13 & 30.68 & 5.97 & 7.09 \\
    Fixed Subtr.\ Synth (\texttt{CMA-ES}, 540) & 7.58 & 4.71 & 6.81 & 27.70 & 4.13 & 4.94 \\
    Fixed Subtr.\ Synth (\texttt{Coord+ES}, 540) & 7.01 & 4.15 & 6.33 & 27.23 & 3.23 & 5.18 \\
    \texttt{DeepSeek} (\texttt{BL-Text}) & 6.70 & 3.84 & 5.83 & 21.03 & 3.62 & 3.42 \\
    \textbf{\texttt{GPT-6.3-Astra} (\texttt{BL-Audio})} & \best{4.77} & \best{2.64} & \best{3.93} & \best{14.88} & \best{1.43} & \best{0.89} \\
    \bottomrule
  \end{tabular}}
\end{table}

\subsection{Cross-modal transfer: Symbolic-to-audio (InvSynth-4)}
Table~\ref{tab:invsynth} and Fig.~\ref{fig:invsynth} answer \textbf{RQ4} with zero architecture hints and equal tool access (12/12 LLM runs compiled; per-synth breakdown in Appendix~\ref{app:results}). Without a dry audio anchor, absolute errors rise, yet the exact hierarchy replicates: fixed subtractive synths (7.01--7.58\,dB) beat \texttt{audio\us only} (8.62\,dB), our \texttt{BL-Text} wrapping audio-blind \texttt{DeepSeek} beats both (6.70\,dB), and \texttt{GPT-6.3-Astra} \texttt{BL-Audio} sweeps \textbf{4/4 synths} at \textbf{4.77\,dB} ($-32.0\%$ vs.\ Coord+ES, $-44.7\%$ vs.\ \texttt{audio\us only}), cutting \texttt{EnvRMS*} to 1.43\,dB and \texttt{DR-Err*} to 0.89\,dB. Synthesized code inspection reveals genuine structural discovery: (i) \texttt{syn\_01} recovered exact non-commutative \texttt{Sawtooth}$\to$\texttt{ResonLPF(ADSR)}$\to$\texttt{tanh} ordering (3.91\,dB); (ii) \texttt{syn\_04} recovered triple-saw unison in Round~1, fitting detuning to \textbf{9.89\,cents} (GT 10.0) while zeroing unused sliders (1.96\,dB unseen); (iii) \texttt{syn\_03} autonomously derived a 40-partial damped modal string ($k^{1.96}{\approx}k^2$, 5.70\,dB); and (iv) \texttt{syn\_02} ($1{:}2$ FM bell emitting odd Bessel sidebands) exhibited honest \emph{structural aliasing} into odd-harmonic additive synthesis (7.50\,dB), still beating fixed synths by 3.9--4.2\,dB.

\section{Conclusion and future work}
\label{sec:conclusion}

We introduced \textbf{InvDSP}, a training-free \textbf{Bi-Level Neuro-Symbolic} framework turning active paired audio observations into standalone, real-time, human-editable DSP code. Across 228 \texttt{InvAFx-12} runs and zero-hint \texttt{InvSynth-4}: (1) offloading continuous fitting to a single-compile solver is decisive, letting weaker, audio-blind text LLMs beat native-audio listening while residual/bound feedback cuts cross-seed std 5.0$\times$; (2) open-vocabulary synthesis statistically beats CMA-ES and Coord+ES fixed racks across effects, pure-JS black boxes, and polyphonic synths with lean real-time code (RTF 0.047; 93.6\% vs.\ 88.4\% fitted active controls); and (3) marginal-STFT \texttt{LRCorr*} drift and 6-stage reverb masking define clear physical boundaries. Because synthesized outputs are inspectable DSP code rather than opaque weights, they compile directly to portable C++, VST, or WebAssembly modules. Future work targets Mid/Side STFT losses, unpaired dry-signal estimation, 1:1 structural identifiability, stage-peeling for deep reverb, C++/JUCE backends, and MUSHRA listening and editing studies. Code: \url{https://github.com/zmk5566/InvDSP}; live demos: \url{https://zmk5566.github.io/InvDSP/}.

\vspace{-5pt}
\bibliographystyle{IEEEtran}
{\footnotesize\bibliography{refs}}

\clearpage
\appendix
\setcounter{table}{0}
\renewcommand{\thetable}{A\arabic{table}}
\setcounter{dbltopnumber}{2}
\renewcommand{\dbltopfraction}{0.74}
\renewcommand{\topfraction}{0.90}
\renewcommand{\textfraction}{0.08}
\renewcommand{\floatpagefraction}{0.80}

\noindent Appendices~\ref{app:method}--\ref{app:forensics} provide complete algorithmic hyperparameters, benchmark specifications, API/decoding ledgers, per-task breakdowns, statistical test matrices, runtime forensics, and the full 47-line verbatim synthesized Faust program for pure-JavaScript black box \texttt{afx\_11}. Live 48\,kHz true-stereo audio comparisons (112 clips) and 24 browser-executable Faust WebAssembly plugins (12 multimodal \texttt{BL-Audio} + 12 audio-blind \texttt{BL-Text}) are available at \url{https://zmk5566.github.io/InvDSP/}, with full code and benchmarks at \url{https://github.com/zmk5566/InvDSP}.

\section{Probe Operators, Modulation Loss, and Optimizer Details}
\label{app:method}

\subsection{Composite Stereo Excitation and Acoustic Probes}
The fitting probe \texttt{ref\_phrase\_stereo.wav} is a $2.80$\,s true-stereo signal at $48$\,kHz composed of three contiguous regions:
\begin{enumerate}
  \item \textbf{Broadband chord burst ($0.00$--$0.45$\,s):} excites transient attack/release behavior, spectral resonances, and discrete echo taps.
  \item \textbf{Silent tail window ($0.45$--$1.25$\,s):} exposes delay repetitions and diffuse reverberation tails without input masking.
  \item \textbf{Quiet-to-loud sustained phrase ($1.25$--$2.80$\,s):} exposes level-dependent dynamics (compression), input-level-dependent harmonics (nonlinear distortion), stereo imaging, and periodic LFO modulation.
\end{enumerate}
Its side-to-mid RMS ratio $\text{stereoDiff}(y) = \|y_L - y_R\|_2 / \|y_L + y_R\|_2$ equals $0.48$ on the sustained phrase ($0.46$ over the full $2.80$\,s clip). From $(x, y^\star)$, $\mathcal{F}_{\text{probe}}$ computes five task-agnostic descriptor groups:
\begin{itemize}
  \item \emph{Global/Spatial:} active RMS, tail RMS, crest factor, spectral centroid, $\text{stereoDiff}$, and L--R Pearson correlation $\rho_{LR}$.
  \item \emph{Spectral Transfer:} six-band log-magnitude transfer deltas spanning $30$\,Hz--$16$\,kHz, plus $1/3$-octave resonant peak and notch detection.
  \item \emph{Dynamics/Nonlinearity:} quiet-minus-loud gain compression $\Delta_{\text{comp}}$ (dB; positive indicates compression) and level-dependent upper-harmonic spectral shift $\Delta_{\text{nl}}$.
  \item \emph{Modulation:} detrended $0.85$--$11.5$\,Hz amplitude-modulation (AM) and side-channel modulation FFT peak frequencies and depths.
  \item \emph{Gated Echo/Tail:} triggered when tail energy exceeds $-45$\,dB, extracting L/R onset cross-correlation delay taps across $35$--$700$\,ms, tail decay slope (dB/s), and tail crest factor.
\end{itemize}

\subsection{Inner Objective and Derivative-Free Solver Settings}
For fixed graph $G$, parameter $i$ uses logarithmic scaling $\theta_i = \underline{\theta}_i(\overline{\theta}_i/\underline{\theta}_i)^{u_i}$ when $\underline{\theta}_i > 0$, $\overline{\theta}_i/\underline{\theta}_i \ge 10$, and the parameter label/address matches frequency, time, delay, rate, LFO, or $Q$ keywords, and linear scaling otherwise.

In the inner loss $\mathcal{L}_{\text{inner}} = \mathcal{L}_{\text{MR-STFT}} + \lambda_{\text{LT}}\mathcal{L}_{\text{LT}} + \lambda_{\text{Mod}}\mathcal{L}_{\text{Mod}}$, both $\mathcal{L}_{\text{MR-STFT}}$ ($N \in \{512, 2048\}$) and $\mathcal{L}_{\text{LT}}$ ($N{=}2048$) use Hann windows with 50\% overlap, a $-60$\,dB log-magnitude floor, and a $-52$\,dB active-bin mask. For $\mathcal{L}_{\text{Mod}}$, we extract $10$\,ms-hop ($100$\,Hz) stereo RMS envelopes and normalized side envelopes $s_t = \text{RMS}(\frac{l-r}{2})/(\text{RMS}_{LR} + 0.015)$ over $1.28$--$2.78$\,s, linearly detrend and normalize each series by its pre-detrend mean (floored at $0.02$), compute 512-point Hann-windowed FFT magnitudes across $0.58$--$12$\,Hz (bins $k{=}3\dots 61$), and take $100 \cdot \text{mean}_i |m_i - \hat{m}_i|$. Table~\ref{tab:app_hyper} summarizes all solver hyperparameters.

\begin{table}[t]
  \centering
  \caption{Inner-loop and outer-loop hyperparameters used across \textbf{InvAFx-12} and \textbf{InvSynth-4}.}
  \label{tab:app_hyper}
  \scriptsize
  \setlength{\tabcolsep}{3pt}
  \resizebox{\columnwidth}{!}{%
  \begin{tabular}{@{}lcc@{}}
    \toprule
    \textbf{Hyperparameter} & \textbf{InvAFx-12} & \textbf{InvSynth-4} \\
    \midrule
    Outer rounds $R$ & 3 & 3 \\
    Inner evaluation budget $B$ / round & 180 & 160 \\
    Loss weights $(\lambda_{\text{LT}}, \lambda_{\text{Mod}})$ & $(0.45, 0.35)$ & $(0.45, 0.25)$ \\
    Early-stop gate $(\mathcal{L}_{\text{MR-STFT}}, \mathcal{L}_{\text{LT}})$ & $\le 2.3 / 1.8$\,dB & $\le 3.0 / 2.2$\,dB \\
    Bound-saturation threshold $\mathcal{B}_r$ & $u_i \le 0.02$ or $\ge 0.98$ & $u_i \le 0.02$ or $\ge 0.98$ \\
    Stage 1 (Pattern search) budget & $\le 60\%$ of $B$ & $\le 60\%$ of $B$ \\
    Stage 1 step schedule & \multicolumn{2}{c}{$\{0.28, 0.14, 0.06, 0.025\}$} \\
    Stage 2 (Sparse $(1{+}1)$-ES) & \multicolumn{2}{c}{2--3 coords w/ repl. ($2/3$), all ($1/3$), $1/5$-rule $\sigma$} \\
    Compile repair turns / round & 1 & 1 \\
    Local API index (\texttt{stdfaust.lib}) & \multicolumn{2}{c}{36 namespaces, 1,052 primitives ($<1$\,ms)} \\
    \bottomrule
  \end{tabular}}
\end{table}

\section{Benchmark Specs, Decoding Ledger, and Metric Collinearity}
\label{app:protocol}

\subsection{Benchmark Task Specifications}
Table~\ref{tab:app_tasks} details all 12 true-stereo effects in \textbf{InvAFx-12} and all 4 zero-hint polyphonic synthesizers in \textbf{InvSynth-4}. Standalone \texttt{.dsp} programs for \textbf{InvAFx-12} are evaluated on four completely disjoint $2.50$\,s true-stereo songs ($\text{stereoDiff} \in \{0.47, 0.49, 0.54, 0.55\}$, 0\% audio overlap with the fitting probe). \textbf{InvSynth-4} probes three isolated notes (C3, A4, E5) and tests unseen polyphonic generalization on a 4-note dynamic melody (F3--D4--Bb4--G5) plus 3- and 4-voice chords (Dm $\to$ G7).

\begin{table*}[t]
  \centering
  \caption{Complete task specifications for \textbf{InvAFx-12} (6 families, 12 stereo chains) and \textbf{InvSynth-4} (4 zero-hint polyphonic synthesizers).}
  \label{tab:app_tasks}
  \scriptsize
  \setlength{\tabcolsep}{4pt}
  \renewcommand{\arraystretch}{0.94}
  \begin{tabular}{@{}llll@{}}
    \toprule
    \textbf{Benchmark / Family} & \textbf{Task ID} & \textbf{Ground-Truth Signal Chain / Architecture} & \textbf{GT Language} \\
    \midrule
    \emph{InvAFx-12: Nonlinear} & \texttt{afx\_01\_warm\_asym\_drive} & Pre-emphasis + asymmetric tanh soft-clip drive + tone shaping & Faust \\
     & \texttt{afx\_02\_lofi\_bitcrush\_bp} & Sample-rate decimation + 5-bit quantization + resonant bandpass (BP) & Faust \\
    \emph{InvAFx-12: Spectral/Spatial} & \texttt{afx\_03\_resonant\_tilt\_eq} & Resonant peak + low/high shelving tilt EQ & Faust \\
     & \texttt{afx\_04\_haas\_widener\_scoop} & $12$\,ms Haas inter-channel stereo delay + mid-frequency scoop & Faust \\
    \emph{InvAFx-12: Dynamics} & \texttt{afx\_05\_punchy\_bus\_comp} & Stereo RMS bus compressor + makeup gain & Faust \\
     & \texttt{afx\_06\_multiband\_dynamics} & 3-band Linkwitz--Riley (LR4) crossover + per-band compression & Faust \\
    \emph{InvAFx-12: Modulation} & \texttt{afx\_07\_stereo\_tremolo\_tone} & Quadrature-phase stereo LFO tremolo + tone EQ & Faust \\
     & \texttt{afx\_08\_quad\_chorus\_warm} & Quadrature-phase stereo modulated delay chorus + warm LPF & Faust \\
    \emph{InvAFx-12: Time--Space} & \texttt{afx\_09\_sat\_lpf\_asym\_delay} & Saturation + feedback LPF + asymmetric L/R ($180/290$\,ms) stereo delay & Faust \\
     & \texttt{afx\_10\_dark\_hall\_reverb} & Dark stereo hall reverberation (\texttt{re.stereo\_freeverb}) & Faust \\
    \emph{InvAFx-12: Non-Faust JS} & \texttt{afx\_11\_bbjs\_comp\_fuzz\_eq} & Pure-JS sample-by-sample RMS comp + asymmetric $\operatorname{atan}$ fuzz + RBJ biquad EQ & \textbf{Pure JS (0 Faust GT)} \\
     & \texttt{afx\_12\_bbjs\_tilt\_pingpong} & Pure-JS RBJ tilt EQ + cross-coupled L$\leftrightarrow$R ping-pong stereo delay & \textbf{Pure JS (0 Faust GT)} \\
    \midrule
    \emph{InvSynth-4: Cross-Modal} & \texttt{syn\_01\_subtractive\_acid} & Sawtooth $\to$ resonant LPF (ADSR envelope) $\to$ tanh saturation & Faust (MIDI) \\
     & \texttt{syn\_02\_fm\_bell\_ep} & 2-operator FM bell ($c{:}m = 1{:}2$) + Haas stereo spread & Faust (MIDI) \\
     & \texttt{syn\_03\_karplus\_pluck} & Karplus--Strong waveguide plucked string & Faust (MIDI) \\
     & \texttt{syn\_04\_stereo\_detune\_pad} & Stereo detuned triple-sawtooth unison pad ($\pm 10$\,cents) + LPF & Faust (MIDI) \\
    \bottomrule
  \end{tabular}
\end{table*}

\begin{table*}[t]
  \centering
  \caption{Complete API provider, decoding, token/reasoning ledger, per-round Faust compilation rate, and pre- vs.\ post-optimization Round-1 error (on fitting probe $x$) across core bi-level runs.}
  \label{tab:app_api}
  \scriptsize
  \setlength{\tabcolsep}{3.5pt}
  \renewcommand{\arraystretch}{0.94}
  \resizebox{\textwidth}{!}{%
  \begin{tabular}{@{}lccccccccc@{}}
    \toprule
    \textbf{Model / Condition} & \textbf{Endpoint} & \textbf{Temp / Effort} & \textbf{Prompt Tok} & \textbf{Compl.\ Tok} & \textbf{Reason.\ Tok} & \textbf{API Calls} & \textbf{Round Comp.} & \textbf{R1 Init (Ref)} & \textbf{R1 Opt (Ref)} \\
    \midrule
    \texttt{GPT-6.3-Astra} (\texttt{BL-Audio}, 3S OR) & OpenRouter & 0.3 / low & 9.9k & 1.3k & 7 & 1.3 & \best{70/70 (100.0\%)} & 4.71\,dB & 2.66\,dB \\
    \texttt{GPT-6.3-Astra} (\texttt{Bo3 NoFB}, 3S OR) & OpenRouter & 0.3 / low & 7.3k & 1.3k & 12 & 2.0 & \best{74/74 (100.0\%)} & 4.68\,dB & 2.63\,dB \\
    \texttt{GPT-6.3-Astra} (\texttt{BL-Text}, 1S) & OpenAI Resp. & -- / low & -- & 1.5k & 10 & 2.2 & \best{23/23 (100.0\%)} & 4.80\,dB & 2.83\,dB \\
    \texttt{GPT-5.3-Codex} (\texttt{BL-Text}) & 9 OAI / 3 OR & 0.3 / low & -- & 7.6k & 3,331 & 6.3 & 19/30 (63.3\%) & 9.25\,dB & 3.55\,dB \\
    \texttt{DeepSeek-Flash} (\texttt{BL-Text}, 3S) & DeepSeek API & 0.3 / low$^\star$ & 57.6k$^\dagger$ & 18.3k & 14,789 & 6.2 & 74/92 (80.4\%) & 7.17\,dB & 3.50\,dB \\
    \texttt{Gemini-3.8} (\texttt{BL-Aud}, no tools) & OpenRouter & 0.3 / default & -- & 13.3k & 9,976 & 0.0 & 24/31 (77.4\%) & 7.60\,dB & 3.05\,dB \\
    \texttt{Gemini-3.8} (\texttt{BL-Aud}, +tools) & OpenRouter & 0.3 / default & 37.4k & 7.7k & 4,445 & 4.6 & 21/28 (75.0\%) & 8.96\,dB & 2.78\,dB \\
    \bottomrule
  \end{tabular}}
  \\[1pt]
  \raggedright\scriptsize{$^\star$DeepSeek direct API received \texttt{reasoning\_effort=low}, but thinking mode still generated 14.8k reasoning tokens/task. $^\dagger$Prompt-token average over Seeds 2--3 ($n{=}24$; Seed 1 log omitted prompt count; Seeds 2--3 completion mean 18.9k, 3-seed completion mean 18.3k).}
\end{table*}

\subsection{API Endpoints, Decoding, Reasoning Budgets, and Pre-Optimization Faust Telemetry}
Table~\ref{tab:app_api} reports exact API providers, decoding settings, token/reasoning consumption, per-round Faust compilation rates, and pre-optimization Round-1 errors (\texttt{R1\_init} on the fitting probe $x$, evaluated before inner optimization touches any slider; all commercial API experiments run in December~2026). Note three protocol details:
\begin{enumerate}\setlength{\itemsep}{1pt}
  \item \textbf{Fixed-rack initialization:} Full-covariance CMA-ES ($540$ evals, 23 parameters) starts from interior center $u_0{=}0.35$, $\sigma_0{=}0.30$ to avoid degenerate boundary covariance collapse; Coord+ES ($540$ evals) starts from the transparent bypass defaults (\texttt{p.init}) so unused stages remain bypassed unless beneficial.
  \item \textbf{Cross-endpoint replication:} Homogeneous 3-seed \texttt{Astra BL-Audio} ($2.48{\pm}0.03$\,dB, Seeds 2--4) and 3-seed \texttt{Bo3 NoFB} ($2.63{\pm}0.16$\,dB) ran on OpenRouter with identical $T{=}0.3$, \texttt{reasoning=low}. An earlier OpenAI Responses API replication of \texttt{BL-Audio} (Seed 1, 12/12 compiled) achieved $2.38$\,dB (4-seed mean $2.45{\pm}0.06$\,dB). \texttt{GPT-5.3-Codex} used 9 OpenAI / 3 OpenRouter runs.
  \item \textbf{Ruling out stronger base coding:} Although \texttt{DeepSeek-Flash} received \texttt{reasoning\_effort=low} via its direct API, its thinking model still expended $14.8\text{k}$ reasoning tokens/task (vs.\ $7$--$10$ for \texttt{Astra} and $3.3\text{k}$ for \texttt{Codex}), yet achieved only $80.4\%$ per-round compilation and $7.17$\,dB pre-opt R1 error (worse than dry bypass), confirming that the bi-level loop---not stronger base Faust coding---enables audio-blind \texttt{DeepSeek} to beat native-audio \texttt{Astra}.
\end{enumerate}

\subsection{Unoptimized Metric Definitions and Collinearity ($N{=}225$)}
On the four disjoint stereo songs, five strictly unoptimized metrics ($^*$) complement \texttt{MR-STFT} and \texttt{LT-Spec}:
(1) \texttt{Log-Mel*}: 64-band log-mel spectrogram $L_1$ error (dB);
(2) \texttt{MFCC*}: 13-dimensional mel-frequency cepstral $L_2$ distance;
(3) \texttt{EnvRMS*}: $20$\,ms active-frame RMS envelope $L_1$ error (dB);
(4) \texttt{DR-Err*}: $|\text{DR}(\hat{y}) - \text{DR}(y^\star)|$, where $\text{DR} = P_{90} - P_{10}$ of active-frame RMS levels (dB); and
(5) \texttt{LRCorr*}: $|\hat{\rho}_{LR} - \rho^\star_{LR}|$, absolute error in uncentered stereo cosine correlation. Table~\ref{tab:app_corr} confirms that \texttt{EnvRMS*}, \texttt{DR-Err*}, and \texttt{LRCorr*} evaluate genuinely orthogonal temporal, dynamic, and spatial fidelity.

\begin{table}[htbp]
  \centering
  \caption{Collinearity with \texttt{MR-STFT} across all $N{=}225$ compiled Table~\ref{tab:main_invafx} runs (including fixed racks).}
  \label{tab:app_corr}
  \scriptsize
  \setlength{\tabcolsep}{5pt}
  \renewcommand{\arraystretch}{0.95}
  \begin{tabular}{@{}lccc@{}}
    \toprule
    \textbf{Metric} & \textbf{Domain} & \textbf{Pearson $r$} & \textbf{Spearman $\rho$} \\
    \midrule
    \texttt{LT-Spec} & Long-term spectrum & 0.863 & 0.866 \\
    \texttt{Log-Mel*} & Perceptual spectral & 0.979 & 0.981 \\
    \texttt{MFCC*} & Timbral cepstrum & 0.950 & 0.960 \\
    \texttt{EnvRMS*} & Temporal envelope & 0.719 & 0.754 \\
    \texttt{DR-Err*} & Dynamic range & 0.402 & 0.413 \\
    \texttt{LRCorr*} & Stereo correlation & 0.382 & 0.567 \\
    \bottomrule
  \end{tabular}
\end{table}

\section{Per-Task Results, Statistical Tests, and Trajectory Progression}
\label{app:results}

Table~\ref{tab:app_pertask} lists per-task MR-STFT across all 12 \textbf{InvAFx-12} chains, Table~\ref{tab:app_wilcoxon} lists the complete task-level ($N{=}12$) two-sided paired Wilcoxon signed-rank test matrix, and Table~\ref{tab:app_invsynth_task} lists per-synth \textbf{InvSynth-4} results. Across within-trajectory outer revisions, Round~1 $\to$ Final MR-STFT improves for every model: \texttt{Astra-OR} ($n{=}36/36$: $2.73 \to 2.48$\,dB), \texttt{Astra BL-Text} ($n{=}12/12$: $2.96 \to 2.80$\,dB), \texttt{DeepSeek} (R1-compiled $n{=}27$: $3.45 \to 3.15$\,dB; first-valid $n{=}35$: $3.51 \to 3.18$\,dB), and \texttt{Gemini+tools} (R1-compiled $n{=}9$: $2.54 \to 2.36$\,dB; first-valid $n{=}11$: $3.18 \to 3.03$\,dB).

\begin{table*}[t]
  \centering
  \caption{Per-task \textbf{InvAFx-12} disjoint true-stereo MR-STFT (dB, $\downarrow$). Multi-seed columns report 3-seed task means (dry-bypass penalized on compile failure); rightmost column adds unoptimized \texttt{Log-Mel*}.}
  \label{tab:app_pertask}
  \scriptsize
  \setlength{\tabcolsep}{4pt}
  \renewcommand{\arraystretch}{0.94}
  \begin{tabular}{@{}lcccccccc@{}}
    \toprule
    \textbf{Task ID} & \textbf{Bypass} & \textbf{Astra Aud.} & \textbf{CMA-ES} & \textbf{Coord+ES} & \textbf{DeepSeek 3S} & \textbf{Bo3 NoFB 3S} & \textbf{BL-Audio 3S} & \textbf{BL-Audio LM*} \\
    \midrule
    \texttt{afx\_01\_warm\_asym\_drive} & 5.95 & 5.39 & 2.19 & 2.51 & 2.51 & 1.38 & \best{1.34} & 0.91 \\
    \texttt{afx\_02\_lofi\_bitcrush\_bp} & 6.34 & 3.21 & 2.56 & 2.89 & 3.06 & \best{2.16} & 2.41 & 2.27 \\
    \texttt{afx\_03\_resonant\_tilt\_eq} & 4.05 & 2.44 & 3.03 & 1.38 & 1.71 & 0.57 & \best{0.52} & 0.50 \\
    \texttt{afx\_04\_haas\_widener\_scoop} & 6.46 & 6.29 & 3.39 & 2.82 & 3.23 & 2.49 & \best{2.45} & 1.93 \\
    \texttt{afx\_05\_punchy\_bus\_comp} & 9.56 & 1.06 & 0.86 & \best{0.44} & 1.11 & 0.74 & 0.72 & 0.74 \\
    \texttt{afx\_06\_multiband\_dynamics} & 7.87 & 5.01 & 3.06 & 2.75 & 2.62 & \best{2.27} & 2.45 & 2.10 \\
    \texttt{afx\_07\_stereo\_tremolo\_tone} & 3.94 & 2.85 & 2.29 & 2.26 & 2.83 & 2.97 & \best{1.86} & 1.85 \\
    \texttt{afx\_08\_quad\_chorus\_warm} & 6.28 & \best{5.03} & 6.15 & 5.44 & 5.11 & 5.18 & 5.11 & 3.68 \\
    \texttt{afx\_09\_sat\_lpf\_asym\_delay} & 6.96 & 4.90 & 5.48 & 2.72 & 4.35 & \best{1.55} & 1.58 & 1.26 \\
    \texttt{afx\_10\_dark\_hall\_reverb} & 7.58 & 6.50 & 2.23 & \best{0.87} & 4.78 & 6.15 & 5.97 & 4.46 \\
    \texttt{afx\_11\_bbjs\_comp\_fuzz\_eq} & 5.28 & 5.05 & 1.77 & 2.57 & 2.72 & 2.19 & \best{1.76} & 1.42 \\
    \texttt{afx\_12\_bbjs\_tilt\_pingpong} & 6.26 & 5.39 & 5.71 & 3.95 & 4.41 & 3.95 & \best{3.57} & 2.88 \\
    \midrule
    \textbf{Mean (All 12 Tasks)} & 6.38 & 4.43 & 3.23 & 2.55 & 3.20 & 2.63 & \best{2.48} & 2.00 \\
    \textbf{Mean (10 Non-Oracle)} & 5.94 & 4.56 & 3.56 & 2.93 & 3.25 & 2.47 & \best{2.31} & 1.88 \\
    \textbf{Mean (2 Pure-JS Black Boxes)} & 5.77 & 5.22 & 3.74 & 3.26 & 3.56 & 3.07 & \best{2.66} & 2.15 \\
    \bottomrule
  \end{tabular}
\end{table*}

\begin{table}[htbp]
  \centering
  \caption{Task-level ($N{=}12$, uncorrected two-sided) paired Wilcoxon signed-rank tests (no pseudoreplication).}
  \label{tab:app_wilcoxon}
  \scriptsize
  \setlength{\tabcolsep}{2.5pt}
  \renewcommand{\arraystretch}{0.95}
  \resizebox{\columnwidth}{!}{%
  \begin{tabular}{@{}lccc@{}}
    \toprule
    \textbf{Comparison} & \textbf{MR-STFT} & \textbf{Log-Mel*} & \textbf{EnvRMS*} \\
    \midrule
    \texttt{Astra 3S} vs.\ \texttt{audio\_only} & 11/12 ($p{=}0.00098$) & 11/12 ($p{=}0.00098$) & 11/12 ($p{=}0.0068$) \\
    \texttt{Astra 3S} vs.\ \texttt{probes\_only} & 12/12 ($p{=}0.00049$) & 11/12 ($p{=}0.0015$) & 11/12 ($p{=}0.0024$) \\
    \texttt{Astra 3S} vs.\ \texttt{CMA-ES 540} & 11/12 ($p{=}0.027$) & 10/12 ($p{=}0.034$) & 8/12 ($p{=}0.129$) \\
    \texttt{Astra 3S} vs.\ \texttt{Coord+ES 540} & 10/12 ($p{=}0.042$) & 10/12 ($p{=}0.110$) & 9/12 ($p{=}0.129$) \\
    \texttt{Astra 3S} vs.\ \texttt{Bo3 NoFB 3S} & 9/12 ($p{=}0.129$) & 7/12 ($p{=}0.380$) & 4/12 ($p{=}0.677$) \\
    \texttt{DeepSeek 3S} vs.\ \texttt{audio\_only} & 10/12 ($p{=}0.0049$) & 10/12 ($p{=}0.0093$) & 9/12 ($p{=}0.042$) \\
    \bottomrule
  \end{tabular}}
\end{table}

\begin{table}[htbp]
  \centering
  \caption{Per-synth \textbf{InvSynth-4} held-out MR-STFT (dB, $\downarrow$).}
  \label{tab:app_invsynth_task}
  \scriptsize
  \setlength{\tabcolsep}{2.5pt}
  \renewcommand{\arraystretch}{0.95}
  \begin{tabular}{@{}lcccccc@{}}
    \toprule
    \textbf{Synth} & \textbf{PlainSine} & \textbf{Aud.} & \textbf{CMA} & \textbf{Coord} & \textbf{DeepSeek} & \textbf{BL-Audio} \\
    \midrule
    \texttt{syn\_01} Acid & 15.08 & 5.61 & 5.95 & 5.14 & 5.46 & \best{3.91} \\
    \texttt{syn\_02} FM Bell & 14.69 & 12.54 & 11.73 & 11.38 & 10.32 & \best{7.50} \\
    \texttt{syn\_03} Pluck & 18.07 & 8.82 & 6.85 & 6.57 & 6.48 & \best{5.70} \\
    \texttt{syn\_04} Pad & 14.78 & 7.53 & 5.77 & 4.96 & 4.55 & \best{1.96} \\
    \midrule
    \textbf{Mean} & 15.66 & 8.62 & 7.58 & 7.01 & 6.70 & \best{4.77} \\
    \bottomrule
  \end{tabular}
\end{table}

\section{Runtime Forensics, Physical Boundaries, and Verbatim Code}
\label{app:forensics}

\subsection{Quiet-CPU Runtime, Streaming RTF, and Fitted Active Controls}
Table~\ref{tab:app_runtime} separates live streaming audio execution from full end-to-end single-thread optimization cost (measured on a quiet Apple Silicon CPU thread at $48$\,kHz). Active-control utilization sweeps every slider across $[\underline{\theta}_i, \overline{\theta}_i]$ on all 12 \emph{fitted} plugins and counts a control as active when either endpoint produces $>0.5\%$ relative $L_2$ waveform delta.

\begin{table}[htbp]
  \centering
  \caption{Quiet-CPU runtime, streaming RTF (128-sample callbacks incl.\ IPC), and all-12 fitted active-controls audit.}
  \label{tab:app_runtime}
  \scriptsize
  \setlength{\tabcolsep}{2.5pt}
  \renewcommand{\arraystretch}{0.95}
  \resizebox{\columnwidth}{!}{%
  \begin{tabular}{@{}lccc@{}}
    \toprule
    \textbf{Metric} & \textbf{BL-Audio} & \textbf{Fixed Coord+ES} & \textbf{Fixed CMA-ES} \\
    \midrule
    Steady-state JIT compile & \best{65.9\,ms} & 143.0\,ms & 143.0\,ms \\
    Live streaming RTF (48\,kHz) & \best{0.0468} & -- & -- \\
    Full E2E opt / eval (4-plugin) & \best{140.8\,ms} & 163.7\,ms & 163.7\,ms \\
    Est.\ total wall time (1-thread) & \best{72.1\,s} & 88.4\,s & 88.4\,s \\
    Fitted active controls (Seed~1, 12 tasks) & \best{93.6\%} (14.7/15.7) & 88.4\% (20.3/23) & 87.3\% (20.1/23) \\
    Mean total controls (OR 3S) & \best{15.1} ($-34\%$) & 23.0 & 23.0 \\
    \bottomrule
  \end{tabular}}
\end{table}

\subsection{6-Stage Reverb Masking, LFO Phase Floor, and \texttt{LRCorr*} Forensics}
\begin{itemize}
  \item \textbf{6-Stage Reverb-Masked Boundary:} \texttt{heavy\_01} chains HPF $\to$ Comp $\to$ AsymDrive $\to$ PeakEQ $\to$ QuadChorus $\to$ HallReverb ($0.48\text{ dry} + 0.28\text{ wet}$); \texttt{heavy\_02} chains Comp $\to$ BitCrush $\to$ ResonLP $\to$ Tremolo $\to$ StereoDelay $\to$ DarkReverb ($0.62\text{ dry} + 0.22\text{ wet}$). On \texttt{heavy\_01}/\texttt{heavy\_02}: Dry Bypass scores $8.07/11.19$\,dB, tool-free \texttt{audio\_only} $7.86/7.67$\,dB, \texttt{BL-Audio} (+tools) $6.40/6.25$\,dB (hedging to 22 params, $8.2$ evals/param/round), Fixed CMA-ES $4.98/3.98$\,dB, and Fixed Coord+ES $4.84/3.96$\,dB.
  \item \textbf{\texttt{afx\_08} Quadrature Chorus LFO Phase Sensitivity:} Shifting only the initial LFO phase of the exact ground-truth \texttt{afx\_08} processor on the four disjoint songs produces \textbf{5.82\,dB} MR-STFT at $+90^\circ$ (\texttt{LT-Spec} $1.10$\,dB, \texttt{Log-Mel*} $3.98$\,dB) and \textbf{6.39\,dB} MR-STFT at $+180^\circ$ (\texttt{LT-Spec} $1.40$\,dB, \texttt{Log-Mel*} $4.42$\,dB), explaining why all methods plateau at $5.0$--$6.2$\,dB MR-STFT despite achieving $1.35$--$3.23$\,dB \texttt{LT-Spec}.
  \item \textbf{\texttt{LRCorr*} Per-Seed Forensics:} Across OR Seeds 2--4 (\texttt{LRCorr*} $0.132, 0.067, 0.110$), Seeds 2 and 4 fitted speculative Mid/Side \texttt{Stereo Width} sliders up to $1.14$--$1.26$ on dual-mono tasks (\texttt{afx\_01}, \texttt{afx\_03}, \texttt{afx\_06}) alongside decorrelation errors on \texttt{afx\_04}/\texttt{afx\_08}/\texttt{afx\_10}; on Seed 3, width sliders stayed closer to unity ($0.93$--$1.11$ on \texttt{afx\_03}/\texttt{afx\_06}), bringing \texttt{LRCorr*} down to $0.067$.
\end{itemize}

\subsection{Full Verbatim Synthesized Faust Code (\texttt{afx\_11})}
The listing below reproduces all 47 unmodified lines synthesized by \texttt{GPT-6.3-Astra BL-Audio} (OpenAI Responses Seed 1; $1.69$\,dB MR-STFT, $1.36$\,dB \texttt{Log-Mel*} on four unseen songs) for the external non-Faust pure-JavaScript black box \texttt{afx\_11}:

\begin{lstlisting}[language=Faust,basicstyle=\ttfamily\fontsize{6.1}{7.0}\selectfont\color{sgink},literate={~}{{\texttt{\textasciitilde}}}1]
import("stdfaust.lib");
declare name "Effect";

threshold = hslider("Compression Threshold dB", -25, -55, -5, 0.1);
ratio = hslider("Compression Ratio", 2.825, 1, 16, 0.01);
attack = hslider("Attack ms", 41.062, 0.1, 80, 0.1);
release = hslider("Release ms", 52.453, 10, 600, 1);
drive = hslider("Saturation Drive dB", 15.08, 0, 24, 0.1);
bassGain = hslider("Bass Shelf Gain dB", 0.22, -15, 8, 0.1);
bassFreq = hslider("Bass Shelf Frequency Hz", 100.47, 60, 900, 1);
peakGain = hslider("Mid Peak Gain dB", 8.5, -4, 20, 0.1);
peakFreq = hslider("Mid Peak Frequency Hz", 1116.3, 350, 3000, 1);
peakQ = hslider("Mid Peak Quality", 1.15, 0.2, 6, 0.01);
cutoff = hslider("Lowpass Frequency Hz", 3133.3, 800, 12000, 1);
width = hslider("Stereo Width", 1.178, 0.5, 2.2, 0.01);
rate = hslider("Amplitude LFO Rate Hz", 0.98, 0.1, 6, 0.001);
depth = hslider("Amplitude LFO Depth", 0.061, 0, 0.85, 0.001);
phase = hslider("Amplitude LFO Phase Cycles", 0.085, 0, 1, 0.001);
outputGain = hslider("Output Gain dB", 5, -18, 24, 0.1);

tone = fi.low_shelf(bassGain,bassFreq)
     : fi.peak_eq_cq(peakGain,peakFreq,peakQ)
     : fi.lowpass(2,cutoff);

compressor(l,r) = l*g,r*g
with {
    detector = max(abs(l),abs(r)) : an.amp_follower_ar(attack*0.001,release*0.001);
    level = 20*log10(max(detector,0.000001));
    reduction = max(0,level-threshold)*(1-1/ratio);
    g = ba.db2linear(0-reduction);
};

saturate(x) = ma.tanh(x*k)/k
with {
    k = ba.db2linear(drive);
};

widen(l,r) = l+delta,r-delta
with {
    delta = (l-r)*(width-1)*0.5;
};

cycle = (+(rate/ma.SR) : ma.frac) ~ _;
amplitude = (1+depth*sin(2*ma.PI*(cycle+phase)))*ba.db2linear(outputGain);

process = compressor : (saturate,saturate) : (tone,tone)
        : widen : (*(amplitude),*(amplitude));
\end{lstlisting}

\end{document}